\documentclass[11pt]{article}   
\usepackage{amsmath}\usepackage{hyperref}\usepackage{wasysym}
\usepackage[font=footnotesize]{caption}\usepackage[T1]{fontenc}\usepackage{latexsym}
\usepackage[english]{babel}\usepackage{cite}\usepackage{enumerate}
\usepackage{bbold}\usepackage[shortlabels]{enumitem}\usepackage[utf8]{inputenc}
\usepackage{dsfont}\usepackage{diagbox}\usepackage{amsfonts}\usepackage{mathtools}      
\usepackage{amssymb}\usepackage{euscript}\usepackage{braket}\usepackage{amssymb}
\usepackage{starfont}\usepackage{color,soul}\usepackage{braket}\usepackage{tensor}        
\usepackage{amsthm}\usepackage{graphicx}\usepackage{slashed}\usepackage{leftidx}
\usepackage{subfigure}\usepackage{bbm}\usepackage{empheq}\usepackage{color}
\usepackage{amsfonts}\usepackage{amssymb}\usepackage{graphicx}
\usepackage{amssymb,epsfig,subfigure}\usepackage{amssymb}\usepackage{comment}
\usepackage[T1]{fontenc}\usepackage{latexsym}\usepackage{cancel}
\usepackage{titlesec}\usepackage[numbers,sort&compress]{natbib}  
\usepackage{float}\usepackage[dvipsnames]{xcolor}
\usepackage[header,title,page,titletoc]{appendix}  
\usepackage[numbers,sort&compress]{natbib}  
\usepackage[paper=a4paper,margin=1in]{geometry}  

\usepackage{tikz}
\usetikzlibrary{arrows.meta, positioning, shapes.geometric, decorations.pathmorphing}
\usetikzlibrary{patterns}

\allowdisplaybreaks[4]   
\numberwithin{equation}{section}
\makeatletter
\renewcommand\section{\@startsection {section}{1}{\z@}%
                                 {-3.5ex \@plus -1ex \@minus -.2ex}
                                   {2.3ex \@plus.2ex}%
                                   {\normalfont\large\bfseries}}
\renewcommand\subsection{\@startsection{subsection}{2}{\z@}%
                                   {-3.25ex\@plus -1ex \@minus -.2ex}%
                                     {1.5ex \@plus .2ex}%
                                     {\normalfont\bfseries}}
\renewcommand\subsubsection{\@startsection{subsubsection}{3}{\z@}%
                                   {-3.25ex\@plus -1ex \@minus -.2ex}%
                                     {1.5ex \@plus .2ex}%
                                     {\normalfont\itshape}}
\makeatother
\def\pplogo{\vbox{\kern-\headheight\kern -29pt
\halign{##&##\hfil\cr&{\ppnumber}\cr\rule{0pt}{2.5ex}&\ppdate\cr}}}
\makeatletter
\def\ps@firstpage{\ps@empty \def\@oddhead{\hss\pplogo}%
  \let\@evenhead\@oddhead 
}
\def\maketitle{\par
 \begingroup
 \def\thefootnote{\fnsymbol{footnote}}
 \def\@makefnmark{\hbox{$^{\@thefnmark}$\hss}}
 \if@twocolumn
 \twocolumn[\@maketitle]
 \else \newpage
 \global\@topnum\z@ \@maketitle \fi\thispagestyle{firstpage}\@thanks
 \endgroup
 \setcounter{footnote}{0}
 \let\maketitle\relax
 \let\@maketitle\relax
 \gdef\@thanks{}\gdef\@author{}\gdef\@title{}\let\thanks\relax}
\makeatother            
\definecolor{rossocorsa}{rgb}{0.83, 0.0, 0.0}
\definecolor{navyblue}{rgb}{0.0, 0.0, 0.5}
\hypersetup{
    colorlinks,
    citecolor=rossocorsa,
    filecolor=navyblue,
    linkcolor=navyblue,
    urlcolor=navyblue
} 

\newcommand\bea{\begin{eqnarray}}\newcommand\eea{\end{eqnarray}}
\newcommand{\be}{\begin{equation}}\newcommand{\ee}{\end{equation}}
\newcommand{\ba}{\begin{align}}\newcommand{\ea}{\end{align}}

\begin{document} 

\begin{titlepage}

\begin{center}

\phantom{ }
\vspace{1cm}
{\bf \Large{Non-local modular Hamiltonian for a DI non CI model:\\ The case of the Maxwell field in $d\neq 4$}}
\vskip 1cm
 Horacio Casini$^*$, Lautaro Saba$^{**}$  
\vskip 0.05in
\small{ \textit{Instituto Balseiro and Centro At\'omico Bariloche}}
\vskip -.4cm
\small{\textit{ 8400-S.C. de Bariloche, R\'io Negro, Argentina}}

\begin{abstract}
We compute the modular Hamiltonian for a Maxwell field in $d\neq 4$, for spherical regions. The result differs from the standard conformal generator valid for CFTs, and gives non-local flows in the angular directions. This is in accordance with general expectations for dilatation invariant theories, based on half-sided modular inclusions, that imply locality in the $r,t$ coordinates. In the case of $d=3$ some non-locality in the radial coordinate is allowed by the existence of topological operators (Wilson loops) of the appropriate dimensionality.  
\end{abstract}
\end{center}

\small{\vspace{7.0 cm}\noindent 
${}^{\text{\text{*}}}$horaciocasini@gmail.com\\
\noindent ${}^{\text{\text{**}}}$lautaro.saba@ib.edu.ar
}

\end{titlepage}

\setcounter{tocdepth}{2}

{\parskip = .4\baselineskip \tableofcontents}
\newpage


\section{Introduction}\label{Sec1}

The modular Hamiltonian $K$ of a region of the space expresses the reduced density matrix $\rho=e^{-K}$ corresponding to that region in a form that is generally more compact than the density matrix itself. As generators of modular flows on operators, $\sigma_s(O)=e^{i\, s\,K} \, O \, e^{-i \, s\, K}$, modular Hamiltonians become well defined mathematically, and  have been historically a  fundamental tool in the algebraic description of quantum field theory (QFT), associated to Tomita-Takesaki theory for von Neumann algebras \cite{haag2012local,borchers2000revolutionizing}. More recently, they have attracted attention in relation to applications of quantum information theory to QFT (e.g. to energy/entropy bounds  \cite{Casini:2008cr,Blanco:2013lea,Bousso:2015wca,ceyhan2020recovering,hollands2025new}, irreversibility theorems \cite{Casini:2017roe,casini2023irreversibility}, and  holographic models \cite{Blanco:2013joa,Faulkner:2013ica,Jafferis:2015del,Faulkner:2017vdd}).  

For a few cases the exact expression of the modular Hamiltonian is known. These chiefly correspond to the case where there is a bifurcate Killing symmetry that leaves the region and the state (generally the vacuum) invariant. The symmetry generator itself then turns out to be the modular Hamiltonian. This is the case of Rindler space, where $K$ is $2\pi$ times the boost generator \cite{Bisognano:1975ih}. For a conformal field theory (CFT), a conformal transformation of this result gives the modular Hamiltonian of a sphere as a generator of special conformal transformations that keeps the sphere invariant \cite{Hislop:1981uh,Casini:2011kv}:
\be
K=2\pi\, \int d^{d-1}x\, \frac{R^2-r^2}{2R}\, T_{00}(x)\,. \label{ds}
\ee
This is an example of a ``local'' modular Hamiltonian, in the sense that it is the integral of a field operator. More precisely, because it is a space-time symmetry generator, the modular flow carries field operators at a point into field operators at a different point. 
A few cases are known with non-local modular flows, corresponding to free massless two dimensional multi-interval examples \cite{Casini:2009vk,Arias:2018tmw,blanco2019modular}. 

In this work we compute the modular Hamiltonian for free Maxwell fields and spheres, for dimensions $d\neq 4$. This case is especially interesting because the Maxwell field for $d\neq 4$ is an example of a model that is dilatation invariant (DI) but not conformal invariant (CI). The conformal mapping from the Rindler space to the sphere cannot be done, and the expression (\ref{ds}) does not hold. In fact, we find a non-local expression for the modular Hamiltonian.  

There is a general expectation that DI leads to CI for a large class of QFT. This can be motivated in two different ways. The first is that dilatation symmetry should naturally be associated to a conserved current $j_\mu=T_{\mu\nu}\,x^\nu$, with $T_{\mu\nu}$ the stress tensor. If this current is conserved it implies zero trace $T_\mu^\mu=0$. This in turn allows to write down the conserved currents for the other conformal symmetry transformations, leading to the enhancement of the symmetry. For theories with a dilatation current and stress tensor, CI has been proved in this way, under some assumptions,  in $d=2$ \cite{polchinski1988scale}.  The existence of the appropriate improvements for the currents was argued in the past for $d=4$ (see for example \cite{dymarsky2015scale,nakayama2013lecture}), and recent AI work \cite{openai2026scale} may have closed the mathematical gaps in this regard. The Maxwell field for $d>4$ avoids this type of argument because it  cannot have dilatation current due to the existence of Wilson loops with dimensionful charges \cite{Benedetti:2022zbb}.  

\begin{figure}[t!]
        \centering
        \includegraphics[width=0.6\linewidth]{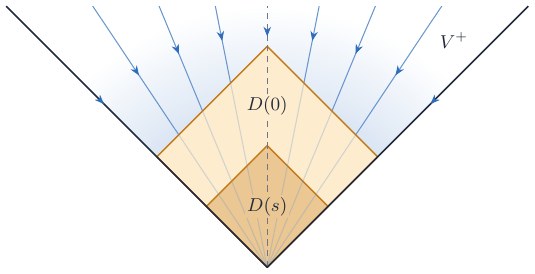}
        \caption{The modular flow of the light-cone $V^+$ pushes the double cone $D=D(0)$ inside itself to a family of contracted double cones $D(s)$. This half-sided modular inclusion tells how the modular flow of $D$ acts on the algebras of the other members of the family $D(s)$, mapping them to the same family but with a different parametrization.}
        \label{fig1a}
    \end{figure}

\begin{figure}[t!]
        \centering
        \includegraphics[width=0.45\linewidth]{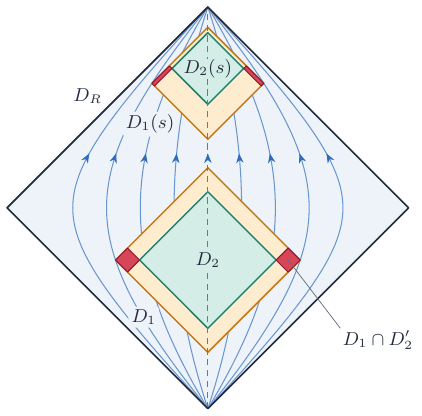}
        \caption{The modular flow of a double cone $D_R$ will move whole algebras of included double cones sharing the same time symmetry axis geometrically according to the usual special conformal transformations that correspond to modular flows in CFTs. The algebraic complement between two such double cones ${\cal A}(D_1)\cap {\cal A}(D_2)'$ will also have the same geometric flow. This algebra is localized in $D_1\cap D_2'$, where the prime means here causal complement. This shows there is a large degree of locality in the flow in the $t,r$ plane.  }
        \label{fig1b}
    \end{figure}

Another heuristic reason for the symmetry enhancement follows an elegantly geometric argument pursued in $d=2$ by Morinelli and Tanimoto \cite{morinelli2019scale}, following work by Guido, Longo and Wiesbrock for theories on the line \cite{guido1998extensions}. This is within the algebraic formulation, and can be applied to any $d$ but  has led to a closed proof  again only for $d=2$. The idea is that for any CFT the missing conformal transformation with respect to a purely DI theory is given precisely by the modular flow of a double cone or ``diamond'', with spherical base at $t=0$. So one is directed to look at the modular flows for spheres in a DI theory and to investigate if they act locally. Dilatations map the future light-cone into itself, and, under certain conditions, the modular group of the light-cone should coincide with dilatations. While this is certainly not easy to prove in general (see  \cite{nakayama2026lecturenotesopenaipaper} for the difficulties on how to separate the geometric dilatations from other symmetries), this is the case for CFTs and free massless models such as the Maxwell field. This granted, the modular flows of the light-cones act locally as half-sided modular inclusions on the double cone algebras (see \cite{borchers2000revolutionizing} for a review on half-sided modular inclusions). That is, they are modular flows that map a double cone algebra inside itself, see figure \ref{fig1a}. The general theory of half-side modular inclusions then allows to understand geometrically how the modular flows of the diamonds themselves act on other diamonds in the family. The action turns out to be precisely the one given by the sought special conformal transformations. Defining the diamond algebras as the intersections of future and past cone algebras ensures that the modular flow of a double cone has to act ``locally'' in the position of other double cones with tips along its time-like symmetry axis, see figure \ref{fig1b}.    

This argument allows us to see clearly why CI is to be quite generally expected in a DI theory.\footnote{It is interesting to note that the AI work \cite{openai2026scale} combines both methods, the traditional one based on conserved currents and the algebraic one to (presumably) close a proof of DI implies CI, under certain general conditions, in $d=4$.} Using the variables $r^\pm=t\pm r$, we call ${\cal A}(a^+,a^-)$ to the algebra of a diamond centered on the time axis where the upper and lower null surfaces are given by $r^+=a^+$, $r^-=a^-$, respectively. The precise action of the modular flow of the diamond $D_R$ of radius $R$ based at $t=0$ on the algebras ${\cal A}(a^+,a^-)$, with $R>a^+>a^->-R$, is
\be
\sigma_s({\cal A}(a^+,a^-))= {\cal A}(a^+(s),a^-(s))\,,\label{flow1}
\ee
where
\be
a^\pm(s)=R\,\frac{(R+ a^\pm)-e^{-2\pi s} \,(R-a^\pm)}{(R+ a^\pm)+e^{-2\pi s} \,(R-a^\pm)}\,.\label{flow2}
\ee
This gives the global flow of the centered double cone algebras. The same geometric action applies to the relative commutants ${\cal A}(D_1)\cap {\cal A}(D_2)'$ of included double cones $D_2\subset D_1$, see figure \ref{fig1b}. This indicates the modular flow has to be local in the time-radial directions in this particular sense, but does not guarantee that the flow is local for fields. It can still be non-local in the angular directions (except for the singular vertical $r=0$ line). For $d=2$ \cite{morinelli2019scale}  These types of arguments are enough, under appropriate conditions, to allow the completion of the proof of the locality of the double cone flow. 

A non-locality in the angular directions, respecting locality in the $t,r$ coordinates, eq. (\ref{flow2}), is precisely what we find for the modular flow of Maxwell fields in $d>4$. For the special case of $d=3$ a particular form of non-locality in the radial coordinate is still allowed by the existence of topological operators (Wilson loops) of the appropriate dimension.

In the next section we treat the case of Maxwell fields for $d\ge 4$. We decompose the theory in decoupled vector harmonics. Each mode is equivalent to one angular mode of a free massless scalar. Modular Hamiltonians are known for these scalar radial modes \cite{Huerta:2022tpq}. The modular flows for the angular modes have the usual local action, see \cite{Buchholz:2006hp,Morinelli:2019whh,Longo:2018nyi}.  Using this result we reconstruct the modular Hamiltonian for the original Maxwell field. Section \ref{three} deals with the case $d=3$ in the same fashion. This model has two peculiarities that differences it from the higher dimensional analogues. The first is that the model is equivalent to a subalgebra of the full massless scalar field. The second is that non-local operators allow for some radial non-locality of the flow. In section \ref{ee} we use the angular mode decomposition to relate the entanglement entropy and mutual information for these models with known results for scalar fields. 
In the final section we end with a brief discussion.     

\section{Maxwell field for $d\ge 4$}
To compute the modular Hamiltonian for a ball we will decompose the Maxwell field in vector harmonics and compare the resulting two dimensional modes in the coordinates $t,r$ with the ones of a scalar field. This reduction was done previously in the work \cite{Casini:2015dsg} for the case $d=4$ in terms of a decomposition of the physical field $F_{\mu\nu}$. Here we find it simpler to follow the approach of \cite{Valentin} where the vector potential $A_\mu$ is decomposed, supplemented by a suitable gauge fixing. The modular Hamiltonian for each mode follows from the known ones corresponding to the modes of a scalar field \cite{Huerta:2022tpq}. Expressing back this result in terms of the Maxwell field we will obtain (\ref{ds}) for $d=4$ and  additional non-local terms in higher dimensions.    

\subsection{Angular mode decomposition}
We use spherical coordinates \((t,r,\Omega)\), where \(t\in\mathbb R\), \(r\geq0\), and \(\Omega=(\theta^1,\ldots,\theta^{d-2})\in S^{d-2}\). The metric reads 
\begin{equation}
ds^2=-dt^2+dr^2+r^2\sum_{A,B=1}^{d-2}\gamma_{AB}(\Omega)d\theta^A d\theta^B.
\end{equation}
The vector spherical harmonics for general dimensions and their properties are described in Appendix \ref{harmonics}. They come in three kinds. The radial ones are simply proportional to the scalar spherical harmonics $Y_{\ell m}(\Omega)$, with the integer $\ell$ labeling the scalar Laplacian eigenvalue 
\be
\lambda_\ell=\ell(\ell+d-3)\,.
\ee
The electric $Y^e_{A,\ell m}(\Omega)$ modes are exact forms,  and the magnetic ones $Y_{A,\ell \sigma}^{\mathrm m}(\Omega)$  have zero divergence. Both are tangential one forms, with index $A$. The labels $m,\sigma$ count degeneracies of the modes,  that are functions of $\ell$. Electric and magnetic modes start at $\ell=1$. Scalar harmonics start at $\ell=0$ but this mode vanishes in the absence of charges by Gauss law constraint, so we will not consider it. For convenience we call $S=(\ell,m)$ and $T=(\ell,\sigma)$ to the two sets of labels.

Decompose the one form field $A_\mu$ as 
\bea\label{eq:potentialExpansion}
A_t(t,r,\Omega)&=&-\sum_{S}
A^t_{\ell m}(t,r)Y_{\ell m}(\Omega),\hspace{.5cm}
A_r(t,r,\Omega)=\sum_{S}
A^r_{\ell m}(t,r)Y_{\ell m}(\Omega),\\
A_A(t,r,\Omega)&=&r\sum_{S}
A^e_{\ell m}(t,r)Y^e_{A,\ell m}(\Omega)
+r\sum_{T}
A^{\mathrm m}_{\ell\sigma}(t,r)Y^{\mathrm m}_{A,\ell\sigma}(\Omega).
\eea

Under a gauge transformation
\bea
A_\mu(t,r,\Omega)&\longrightarrow A_\mu(t,r,\Omega)+\partial_\mu\chi(t,r,\Omega),\hspace{.5cm}
\chi(t,r,\Omega)&=\sum_{S}
\chi_{\ell m}(t,r)Y_{\ell m}(\Omega),
\eea
the mode coefficients transform as
\bea
A^t_{\ell m}(t,r)&\longrightarrow & A^t_{\ell m}(t,r)-\partial_t\chi_{\ell m}(t,r),\hspace{.5cm}
A^r_{\ell m}(t,r)\longrightarrow A^r_{\ell m}(t,r)+\partial_r\chi_{\ell m}(t,r),\\
A^e_{\ell m}(t,r)&\longrightarrow & A^e_{\ell m}(t,r)
+\frac{\sqrt{\lambda_\ell}}r\chi_{\ell m}(t,r),\hspace{.5cm}
A^{\mathrm m}_{\ell\sigma}(t,r)\longrightarrow  A^{\mathrm m}_{\ell\sigma}(t,r).
\eea
We are then allowed to choose the gauge
\begin{equation}\label{eq:electricGauge}
A^e_{\ell m}(t,r)=0.
\end{equation}
This is the spherical gauge used in \cite{Valentin}. It removes the gradient part of \(A_A(t,r,\Omega)\) on each sphere and ensures that the vector potential is expressed in terms of $F_{\mu\nu}$ locally in the radial coordinate. 

The expansion of the field strength is
\bea
F^r_{tr,\ell m}(t,r,\Omega)&= &
[\partial_t A^r_{\ell m}(t,r)+\partial_r A^t_{\ell m}(t,r)]Y_{\ell m}(\Omega),\hspace{.5cm}
F^r_{tA,\ell m}(t,r,\Omega)=A^t_{\ell m}(t,r)D_A Y_{\ell m}(\Omega),\nonumber\\
F^r_{rA,\ell m}(t,r,\Omega)&=& -A^r_{\ell m}(t,r)D_A Y_{\ell m}(\Omega),\hspace{.5cm}
F^r_{AB,\ell m}(t,r,\Omega)=0,\nonumber\\
F^{\mathrm m}_{tr,\ell\sigma}(t,r,\Omega)&=& 0,\hspace{.5cm}
F^{\mathrm m}_{tA,\ell\sigma}(t,r,\Omega)=
r\,\partial_t A^{\mathrm m}_{\ell\sigma}(t,r)Y^{\mathrm m}_{A,\ell\sigma}(\Omega),\nonumber\\
F^{\mathrm m}_{rA,\ell\sigma}(t,r,\Omega)&=&
\partial_r[rA^{\mathrm m}_{\ell\sigma}(t,r)]Y^{\mathrm m}_{A,\ell\sigma}(\Omega),\hspace{.5cm}
F^{\mathrm m}_{AB,\ell\sigma}(t,r,\Omega)=
rA^{\mathrm m}_{\ell\sigma}(t,r)\mathcal Y^{\mathrm m}_{AB,\ell\sigma}(\Omega), \label{ma}
\eea
where $D_A$ is the covariant derivative on the sphere and $\mathcal Y^{\mathrm m}_{AB,\ell\sigma}$ is the exterior derivative of the magnetic modes, eq. (\ref{situ}). 

Inserting this into the Lagrangian 
\be
L=-\frac{1}{4}\int d\Omega \, dr\, r^{d-2}\, F_{\mu\nu}F^{\mu\nu}\,,
\ee
and integrating over the angular variables, orthogonality separates two sectors and their angular modes 
\bea \label{18}
L(t) &=& \sum_{S} L^r_{\ell m}(t) + \sum_{T} L^{\mathrm m}_{\ell\sigma}(t),\\
L^{\mathrm m}_{\ell\sigma}(t)&=& \frac12\int_0^\infty dr\,r^{d-2}
\Bigg[(\partial_t A^{\mathrm m}_{\ell\sigma}(t,r))^2
-\left(\partial_r A^{\mathrm m}_{\ell\sigma}(t,r)
+\frac{A^{\mathrm m}_{\ell\sigma}(t,r)}r\right)^2
-\frac{\kappa_\ell}{r^2}A^{\mathrm m}_{\ell\sigma}(t,r)^2\Bigg],\nonumber\\
L^r_{\ell m}(t)&=& \frac12\int_0^\infty dr\,r^{d-2}
\Bigg[(\partial_t A^r_{\ell m}(t,r)+\partial_r A^t_{\ell m}(t,r))^2+\frac{\lambda_\ell}{r^2}
\left(A^t_{\ell m}(t,r)^2-A^r_{\ell m}(t,r)^2\right)\Bigg],\nonumber
\eea
where we have written
\be
\kappa_\ell=(\ell+1)(\ell+d-4)\,.
\ee

For convenience we will suppress the variables $t,r$ in the arguments of the modes. The momenta conjugate to \(A^{\mathrm m}_{\ell\sigma}\) and \(A^r_{\ell m}\) are
\be
\pi^{\mathrm m}_{l\sigma}= r^{d-2}\partial_t A^{\mathrm m}_{\ell\sigma}\,, \hspace{1cm}
\pi^r_{\ell m}= r^{d-2}\left[\partial_t A^r_{\ell m}+\partial_r A^t_{\ell m}\right]\,,\label{me}
\ee
and the constraint
\be
A^t_{\ell m}=\frac{\partial_r\pi^r_{\ell m}}
{\lambda_\ell r^{d-4}}\,.\label{c}
\ee
Introducing the canonical pairs
\bea \nonumber
\phi^{\mathrm m}_{\ell\sigma}&=& r^{(d-2)/2}A^{\mathrm m}_{\ell\sigma},\hspace{.5cm}
P^{\mathrm m}_{\ell\sigma}=r^{-(d-2)/2}\pi^{\mathrm m}_{\ell\sigma},\\
\phi^r_{\ell m}&=& \frac{\pi^r_{\ell m}}
{\sqrt{\lambda_\ell}\,r^{(d-4)/2}},\qquad
P^r_{\ell m}=-\sqrt{\lambda_\ell}\,r^{(d-4)/2}A^r_{\ell m}, \label{mi}
\eea
the Hamiltonians obtained from \eqref{18}, after eliminating total derivatives, are equal for the two sets of modes: 
\bea\label{eq:HV}
&& H^{\mathrm m}_{\ell\sigma} = \frac12\int_0^\infty dr\,
\Bigg[(P^{\mathrm m}_{\ell\sigma})^2
+(\partial_r\phi^{\mathrm m}_{\ell\sigma})^2+\frac{\nu_{\ell d}}{r^2}
(\phi^{\mathrm m}_{\ell\sigma})^2\Bigg], \label{h1}\\
&& H^{\mathrm r}_{\ell m} = \frac12\int_0^\infty dr\,
\Bigg[(P^{\mathrm r}_{\ell m})^2
+(\partial_r\phi^{\mathrm r}_{\ell m})^2+\frac{\nu_{\ell d}}{r^2}
(\phi^{\mathrm r}_{\ell m})^2\Bigg],\label{h2}
\eea
with 
\be
\nu_{\ell d}=\ell(\ell+d-3)+(d-2)(d-4)/4\,.\label{opo}
\ee

The change of variables preserves the ball algebra: angular projections, rescalings, and the canonical interchange all act at fixed radius.
Explicitly, using (\ref{ma}), (\ref{me}), (\ref{mi}),
\begin{equation}\label{eq:fieldProjections}
\begin{aligned}
\phi^r_{\ell m}(t,r)&=\frac{r^{d/2}}{\sqrt{\lambda_\ell}}
\int_{S^{d-2}}d\Omega\,Y_{\ell m}(\Omega)F_{tr}(t,r,\Omega),\\
\phi^{\mathrm m}_{\ell\sigma}(t,r)&=\frac{r^{(d-4)/2}}{2\kappa_\ell}
\int_{S^{d-2}}d\Omega\,\mathcal Y^{\mathrm m AB}_{\ell\sigma}(\Omega)
F_{AB}(t,r,\Omega).
\end{aligned}
\end{equation}
The momenta are similarly reconstructed from the mixed components in (\ref{ma}).

\subsection{$K$ from the scalar field identification}

The angular mode Hamiltonians (\ref{h1}), (\ref{h2}), exactly coincide with the Hamiltonians for the angular decomposition of a massless scalar field of angular momentum $l$ in $d$ dimensions \cite{Huerta:2022tpq}. Therefore, mode by mode, the vacuum state and algebra inside the interval $r\in (0,R)$ are isomorphic to the scalar ones, though of course the degeneracy of modes for each $l$ is different. 
For the scalar field, the angular decomposition of (\ref{ds}) gives the expression of the modular Hamiltonian for the interval $(0,R)$ on each angular mode, and this is local in terms of the mode variables \cite{Huerta:2022tpq}. Equivalently, changing coordinates, the radial theory of each mode is mapped to a massive field in $d=2$ AdS space,  and the locality of the modular Hamiltonian for the angular modes can be understood as originated in a geometric symmetry \cite{abate2026exact}.

Therefore, using the result in \cite{Huerta:2022tpq}, the modular Hamiltonian for each angular mode in (\ref{h1}), (\ref{h2}) has the same local structure: 
\begin{equation}
K_\ell
=\pi\int_0^Rdr\,\frac{R^2-r^2}{2R}
\Bigg[P^2+(\partial_r\phi)^2+
\frac{\nu_{\ell d}}{r^2}\,\phi^2\Bigg].\label{modi}
\end{equation}
This already shows that the modular flow for the Maxwell field will be local in the $t,r$ variables, with the usual point-like transformations given by (\ref{flow2}). The reason is that the flow for the angular modes of the scalar field moves field operators in this local way since the theory is conformal. This is inherited by the $\phi^r_{\ell m}, \phi^{\mathrm m}_{l\sigma}$ modes of the Maxwell field, because their radial theories are equal to the scalar field ones. Therefore, the flow for the double cone algebras has the form (\ref{flow1}), as expected by the half-sided modular inclusion argument. The same is true for the expected flow of the relative commutant ``spherical corona'' algebras of figure \ref{fig1b}.    

The flow could not be local in the angular directions for $d>4$. Otherwise the theory would have a special conformal symmetry and would be conformally invariant. Then, it remains to show that the modular Hamiltonian is non-local in the angular directions. We will have to change back the variables to the components of $F_{\mu\nu}$. 

Since the result should differ from (\ref{ds}) we will first compute the energy density from 
\begin{equation}\label{eq:maxwellStressTensor}
T_{\mu\nu}
=F_{\mu\rho}F_\nu{}^\rho-\frac14g_{\mu\nu}F^2.
\end{equation}
We get for the  energy density of the Maxwell field integrated over spheres
\bea\label{eq:stressIntegratedA}
&&\mathcal E
:=r^{d-2}\int_{S^{d-2}}d\Omega\,T_{00}\\
&&=\frac12\sum_{\mathrm S}\Bigl[
r^{d-2}\bigl(\partial_t A^r_{\ell m}
+\partial_r A^t_{\ell m}\bigr)^2
+\lambda_\ell\, r^{d-4}
\bigl((A^t_{\ell m})^2+(A^r_{\ell m})^2\bigr)\Bigr]\nonumber\\
&&+\frac12\sum_{\mathrm T}r^{d-2}\Bigg[
\bigl(\partial_t A^{\mathrm m}_{\ell\sigma}\bigr)^2
+\left(\partial_r A^{\mathrm m}_{\ell\sigma}
+\frac{A^{\mathrm m}_{\ell\sigma}}r\right)^2
+\frac{\kappa_\ell}{r^2}(A^{\mathrm m}_{\ell\sigma})^2\Bigg].\nonumber
\eea
Set \(\alpha=(d-4)/2\). Using the definitions
\eqref{mi}, together with the
constraint \eqref{c}, gives
\bea
&& \mathcal E
={}\frac12\sum_{\mathrm S}\Bigg[
(P^r_{\ell m})^2
+\left(\partial_r\phi^r_{\ell m}
+\frac\alpha r\phi^r_{\ell m}\right)^2
+\frac{\lambda_\ell}{r^2}(\phi^r_{\ell m})^2\Bigg]\nonumber \\
&&+\frac12\sum_{\mathrm T}\Bigg[
(P^{\mathrm m}_{\ell\sigma})^2
+\left(\partial_r\phi^{\mathrm m}_{\ell\sigma}
-\frac\alpha r\phi^{\mathrm m}_{\ell\sigma}\right)^2
+\frac{\kappa_\ell}{r^2}(\phi^{\mathrm m}_{\ell\sigma})^2\Bigg].
\eea
Finally, let the energy density in the reduced theory of the modes  (\ref{h1}), (\ref{h2}) be
\begin{equation}
h=
\frac12\sum_{\mathrm S}\left((P^{\mathrm r}_{\ell m})^2
+(\partial_r\phi^{\mathrm r}_{\ell m})^2+\frac{\nu_{\ell d}}{r^2}
(\phi^{\mathrm r}_{\ell m})^2 \right)
+\frac12\sum_{\mathrm T}\left( (P^{\mathrm m}_{\ell\sigma})^2
+(\partial_r\phi^{\mathrm m}_{\ell\sigma})^2+\frac{\nu_{\ell d}}{r^2}
(\phi^{\mathrm m}_{\ell\sigma})^2\right)\,.
\end{equation}
 Then
\begin{equation}\label{eq:stressDensityRelation}
\mathcal E= h
+\frac{d-4}{4}\,\partial_r\left[
\frac1r\left(\sum_{\mathrm S}(\phi^r_{\ell m})^2
-\sum_{\mathrm T}(\phi^{\mathrm m}_{\ell\sigma})^2\right)\right].
\end{equation}
The derivative term is the difference between the canonical energy density of the radial modes and the one in the stress tensor for the Maxwell field. Notice this term vanishes for $d=4$.

Inserting this back into the sum of the modular Hamiltonians for each mode (\ref{modi}) we get, after integrating by parts,
\begin{equation}\label{eq:canonicalK}
K={}2\pi\int_{r<R} d^{d-1}x\,
\frac{R^2-r^2}{2R}T_{00}
+\frac{\pi(d-4)}{2R}\Bigg[
\sum_T
\int_0^Rdr\,(\phi^{\mathrm m}_{\ell\sigma})^2
-\sum_{S}
\int_0^Rdr\,(\phi^r_{\ell m})^2\Bigg].
\end{equation}
Writing the bracket in terms of $F_{\mu\nu}$, using
\bea\label{eq:phiVMaxwell}
(\phi^{\mathrm m}_{\ell\sigma})^2
&=& \frac{r^{d-4}}{4\kappa_\ell^2}
\left[\int_{S^{d-2}}d\Omega\,\mathcal Y^{\mathrm m AB}_{\ell\sigma}(\Omega)
F_{AB}\right]^2\,,\\
(\phi^r_{\ell m})^2 &=& \frac{r^d}{\lambda_\ell}
\left[\int_{S^{d-2}}d\Omega\,Y_{\ell m}(\Omega)F_{tr}\right]^2\,,
\eea
we get 
\bea\label{eq:finalKMaxwell}
\hspace{-2.5cm} && K = K_{\textrm{local}}
+\frac{\pi(d-4)}{2R}\left[
\sum_{T}
\int_0^Rdr\,\frac{r^{d-4}}{4\kappa_\ell^2}
\left(\int_{S^{d-2}}d\Omega\,
\mathcal Y^{\mathrm m AB}_{\ell\sigma}(\Omega)F_{AB}\right)^2\right.\\
&& \hspace{6cm}\left.-\sum_{S}
\int_0^Rdr\,\frac{r^d}{\lambda_\ell}
\left(\int_{S^{d-2}}d\Omega\,Y_{\ell m}(\Omega)F_{tr}\right)^2
\right].\nonumber
\eea
Here $K_{\textrm{local}}$ is the first term in (\ref{eq:canonicalK}). 
The number $\lambda_\ell$ is the eigenvalue of the positive Laplacian $(-D^2)$ with normalized eigenvector $Y_{\ell m}(\Omega)$, and $\kappa_\ell$ is the eigenvalue of the positive operator\footnote{This is in fact the Hodge Laplacian on two-forms on the sphere.} $\Delta_2=-D^2 +2(d-4)$ as acting on two forms, with normalized eigenvectors $(2\kappa_\ell)^{-\frac{1}{2}}\, \mathcal Y^{\mathrm m}_{AB,\ell\sigma}(\Omega)$ (see Appendix \ref{harmonics}). Then we could also write expression (\ref{eq:finalKMaxwell}) as
\bea\label{eq:finalKMaxwellAngularInverse}
 && \hspace{-1.5cm} K
=K_{\mathrm{local}}+\frac{\pi(d-4)}{2R}\int_0^Rdr\,
\left[\frac{r^{d-4}}2\int d\Omega\,d\Omega'\,
F^{AB}(r,\Omega)\,(\Delta_2)^{-1}_{ABCD}(\Omega,\Omega')\,F^{CD}(r,\Omega')\right.\nonumber\\
&&\hspace{3cm} \left.-r^d\int d\Omega\,d\Omega'\,
F_{tr}(r,\Omega)\,(-D^2)^{-1}(\Omega,\Omega')\,F_{tr}(r,\Omega')\right].
\eea
The corrections correspond to magnetic and electric non-local terms in
the angular variables. They are local in the radial coordinate. For \(d=4\), their common prefactor vanishes
and $K=K_{\mathrm{local}}$, as corresponds for a CFT.

\section{The case of $d=3$}
\label{three}

The case $d=3$ is special in two ways, and we treat it separately. On one hand, the Maxwell field on $d=3$ is related to a free massless scalar $\phi$ by
\be
F_{\mu\nu}= \epsilon_{\mu\nu\sigma} \,\partial^\sigma \phi\,.\label{epsi}
\ee
Then the algebra of a Maxwell field in a double cone $D$ is equivalent to the algebra of the {\sl derivatives} of a scalar in $D$. As such, it is a subalgebra of the algebra of the scalar field (a CFT) in $D$. Therefore, the Maxwell field is formed only by descendants of the scalar and the absence of the primary field $\phi$ is what makes it non conformal. Of course, the model can be extended to the scalar one making it conformal. Thus, the failure of CI here is in a certain sense artificial, and can be eliminated in the extended theory, that also has dilatation current. In contrast, the Maxwell field for $d>4$ cannot be extended, and no dilatation current exists in this case. 

The relation of the extended theory of $\phi$ to the submodel of $\partial_\mu\phi$ is given by the symmetry $\phi\rightarrow \phi+c$, under which the submodel is neutral. This symmetry is spontaneously broken because charged operators such as $e^{i\, \int \alpha \,\phi}$, with $\alpha$ a smearing function with non-zero integral, have non zero expectation value. This means the distinction between the two algebras cannot be maintained for infinite regions \cite{roberts1974spontaneously}, such as a light-cone region, where the two algebras coincide. The intersection of cone algebras gives the algebra of the scalar in a double cone that contains the one of the Maxwell field. Then, the arguments about the locality of the flow for centered double cone algebras also hold in this case. For an unbroken symmetry, the vacuum state is invariant under the conditional expectation that maps the charged algebra into the chargeless one, and this implies the modular flows of the vacuum for the two algebras coincide. In the present case, with a broken symmetry, this is not the case, and the modular flow for the Maxwell field must differ from the standard flow for the scalar.     

The other feature that makes the $d=3$ case special is the following. In any dimension the Maxwell field gives two closed forms, $F$ and $F^*$, that are not exact, in the sense that they are not the exterior derivative of a physical form field. Because of the conservation, the fluxes of these forms on a surface $\Sigma$ of the appropriate dimension commute with operators along the surface except at the boundary $\partial \Sigma$. So $\int_\Sigma F$, or its dual version $\int_{\Sigma^*} F^*$, can be thought of as operators localized in the boundary $\partial \Sigma$, $\partial \Sigma^*$, that are ``non-local'', in the sense that they are not generated by field operators in $\partial \Sigma$ or $\partial \Sigma^*$. Of course, they are locally generated by fields along $\Sigma, \Sigma^*$.  These are for example the Wilson loops, that are exponentials of $\oint A_\mu\, dx^\mu$, and the dual electric fluxes ('t Hooft loops). 
The localization of these topological operators is along curves of dimension $1$ and surfaces of dimension $d-3$. The angular spheres have dimension $d-2$. Then, for $d\ge 4$ the non-local operators inside the angular spheres are homotopically trivial inside the sphere, and have a local expression in terms of the fields in the angular sphere. For $d=3$ however, the Wilson loops on a circle are genuinely non-local in the circle, and we have two possible algebras for circles, i.e., containing or not the Wilson loops, or magnetic fluxes with boundary in the circle. This magnetic flux is the generator of the symmetry in the scalar field interpretation. As we will see, this plays a role in the expression of the modular Hamiltonian for $d=3$.        

 For $d=3$ the angular variable is just the polar coordinate $\theta$. Then the real scalar harmonics are simply
\begin{equation}\label{eq:dThreeScalarHarmonics}
Y_{00}(\theta)=\frac1{\sqrt{2\pi}},\qquad
Y_{\ell c}(\theta)=\frac{\cos(\ell\theta)}{\sqrt{\pi}},\qquad
Y_{\ell s}(\theta)=\frac{\sin(\ell\theta)}{\sqrt{\pi}},\qquad \ell\geq1.
\end{equation}
There are two degeneracy labels \(m\in\{c,s\}\). 
The normalized electric one-form are the gradients of these functions and in addition there is a single magnetic one form, with zero divergence:
\begin{equation}\label{eq:dThreeElectricHarmonics}
Y^e_{\theta,\ell m}(\theta)=\frac{\partial_\theta Y_{\ell m}(\theta)}{\ell}, \hspace{.7cm}Y^{\mathrm m}_\theta(\theta)=\frac1{\sqrt{2\pi}}\,.
\end{equation}

The expansion of the potential is
\bea\label{eq:dThreePotentialExpansion}
&& A_t(t,r,\theta)=-A^t_{00}(t,r)Y_{00}(\theta)
-\sum_{\ell,m} A^t_{\ell m}(t,r)Y_{\ell m}(\theta),\\
&& A_r(t,r,\theta)=A^r_{00}(t,r)Y_{00}(\theta)
+\sum_{\ell,m} A^r_{\ell m}(t,r)Y_{\ell m}(\theta), \nonumber\\
&& A_\theta(t,r,\theta)=r\sum_{\ell,m}
A^e_{\ell m}(t,r) Y^e_{\ell m}(\theta)
+rA^{\mathrm m}(t,r)Y^{\mathrm m}_\theta(\theta).\nonumber
\eea
Again, a gauge choice eliminates the electric components 
$A^e_{\ell m}(t,r)=0$. 

The field strengths for the modes are
\bea
&& F^r_{tr,\ell m}(t,r,\theta)
=[\partial_t A^r_{\ell m}(t,r)+\partial_r A^t_{\ell m}(t,r)] Y_{\ell m}(\theta), \hspace{.5cm}
F^r_{t\theta,\ell m}(t,r,\theta)
=A^t_{\ell m}(t,r)\partial_\theta Y_{\ell m}(\theta),\nonumber \\
&& F^r_{r\theta,\ell m}(t,r,\theta)
=-A^r_{\ell m}(t,r)\partial_\theta Y_{\ell m}(\theta),\hspace{.5cm}
F^{\mathrm m}_{tr}(t,r,\theta)=0,\nonumber \\
&& F^{\mathrm m}_{t\theta}(t,r,\theta)
=r\,\partial_t A^{\mathrm m}(t,r)Y^{\mathrm m}_\theta(\theta),\hspace{.5cm}
F^{\mathrm m}_{r\theta}(t,r,\theta)
=\partial_r[rA^{\mathrm m}(t,r)]Y^{\mathrm m}_\theta(\theta).\label{35}
\eea

Computing the Hamiltonian, integrating over $\theta$,  and defining the canonical variables
\bea 
&& \phi^{\mathrm m}=\sqrt r\,A^{\mathrm m},\qquad
P^{\mathrm m}=\frac{\pi^{\mathrm m}}{\sqrt r}
=\partial_t\phi^{\mathrm m}, \label{36}\\
&& \phi^r_{\ell m}=\frac{\sqrt r}{\ell}\pi^r_{\ell m},\qquad
P^r_{\ell m}=-\frac{\ell}{\sqrt r}A^r_{\ell m},\label{37}
\eea
with the constrain
\be
A^t_{\ell m}=r\,\frac{\partial_r\pi^r_{\ell m}}{\ell^2}\,,
\ee
we get two sectors with Hamiltonian densities
\bea
h_{\mathrm m}&=& \frac12\left[
(P^{\mathrm m})^2+(\partial_r\phi^{\mathrm m})^2
+\frac3{4r^2}(\phi^{\mathrm m})^2\right],\\
h_{r,\ell m}&=& \frac12\left[
(P^r_{\ell m})^2+(\partial_r\phi^r_{\ell m})^2
+\frac{\ell^2-\frac14}{r^2}(\phi^r_{\ell m})^2\right].
\eea
Note the magnetic sector has only one mode. The modular Hamiltonian for each mode then has the form (\ref{modi}). 

To understand the structure of the modular Hamiltonian we compute the energy density of the Maxwell field integrated over the angle
\be\label{eq:dThreeStressDensityRelation}
\mathcal E=r\int_0^{2\pi}d\theta\,T_{00}(0,r,\theta)
=h_{\mathrm m}+\sum_{\mathrm S}h_{r,\ell m}
-\frac14\partial_r\left[
\frac{\sum_{\mathrm S}(\phi^r_{\ell m})^2
-(\phi^{\mathrm m})^2}r\right]. 
\ee
Therefore, the modular Hamiltonian has the form 
\begin{equation}
K=2\pi\int_0^Rdr\,\frac{R^2-r^2}{2R}
\left[h_{\mathrm m}
+\sum_{S}h_{r,\ell m}\right]= 2\pi\int_0^Rdr\,\frac{R^2-r^2}{2R} \left( \mathcal E  +\frac14\partial_r\left[
\frac{\sum_{\mathrm S}(\phi^r_{\ell m})^2
-(\phi^{\mathrm m})^2}r\right]   \right). \label{yi}
\end{equation}
From (\ref{35}), (\ref{36}), (\ref{37}), we get
\bea
&& \phi^r_{\ell m}(0,r)^2
=\frac{r^3}{\ell^2}\left[
\int_0^{2\pi}d\theta\,Y_{\ell m}(\theta)F_{tr}(0,r,\theta)\right]^2,\\
&& \phi^{\mathrm m}(0,r)^2
=\frac1{2\pi r}\left[
\int_0^r d\rho\int_0^{2\pi}d\theta\,
F_{r\theta}(0,\rho,\theta)\right]^2.
\eea
Integrating by parts in (\ref{yi}) and using these expressions we finally get
\be
 K=K_{\mathrm{local}}+\frac{\pi}{2R}\int_0^Rdr\,
\left[r^3\int_0^{2\pi}d\theta\,
F_{tr}(r,\theta)[(-\partial_\theta^2)^{-1}F_{tr}](r,\theta) -\frac1{2\pi r}
\Phi_B(r)^2\right], \label{beta}
\ee
where $K_{\textrm{local}}$ has the usual expression (\ref{ds}), and $\Phi_B(r)$ is the magnetic flux  over a disk of radius $r$:
\be
\Phi_B(r)=\int_0^r d\rho\int_0^{2\pi}d\theta\,
F_{r\theta}(\rho,\theta)\,.
\ee
The first term in the brackets can also be written in terms of the non-local kernel
\be
(-\partial^2_\theta)^{-1}(\hat{r},\hat{r}')=\frac{1}{4\pi}\left((\pi-\arccos(\hat{r}\cdot \hat{r}'))^2-\frac{\pi^2}{3}\right)\,.
\ee

The radial-electric correction is local in \(r\) and non-local in
\(\theta\), and corresponds to the non-local term that appears for $d>4$ \eqref{eq:finalKMaxwellAngularInverse}. The last term is new and is also non-local in
\(r\). Consequently, simply substituting \(d=3\) in
\eqref{eq:finalKMaxwellAngularInverse} would miss this second correction.

The non zero commutator of $\Phi_B^2(r)$ with the field is 
\be
[\Phi_B^2(r),F_{t\theta}(r',\theta)]=2 i\,r\,\delta(r-r')\, \Phi_B(r)\,.
\ee
  Therefore, this term does not alter the locality of the flow (\ref{flow1}) for the algebras of concentric double cones. However, apparently, it seems to contradict the locality of the flow for annular regions of the form $D_1\cap D_2'$ in figure \ref{fig1b}, where $D_2\subset D_1$. In fact, this is not the case, because the algebra ${\cal A}(D_1)\cap ({\cal A}(D_2))'$ contains the non-local operator $\Phi_B(r)$, for $r \in (R_2,R_1)$ on top of the fields in $D_1\cap D_2'$. Formally, 
  \be
{\cal A}(D_1)\cap ({\cal A}(D_2))'={\cal A}(D_1\cap D_2')\vee \{\Phi_B(r)\}\,,
\ee  
where $\vee$ gives the algebra generated by the two.  
  Therefore the compatibility of the half-sided translation argument with a non-locality in the radial direction is only possible by the existence of non-local sectors in this model for the algebras of annular regions. As explained above, this does not happen  for higher dimensions.        

It is interesting to write this modular Hamiltonian in terms of the theory of the derivatives of the scalar field. The energy density of the Maxwell field is equivalent to the canonical energy density of the scalar
\be
T^{\textrm{Maxwell}}_{00}=T_{00}^C=\frac{1}{2}\left((\dot \phi)^2+(\nabla\phi)^2 \right)\,.
\ee
 Then, replacing (\ref{epsi}) in (\ref{beta}) we have
\bea
K_{\partial\phi} &=& \pi\int_{r<R}\,\frac{R^2-r^2}{2R}T^{C}_{00}+\frac{\pi}{2R}\int_{r<R}\,\bigl[\phi-\bar\phi\bigr]^2-\frac1{4R}\int_{0}^R\frac{dr}{r}Q_r^2,
\eea
with
\bea
Q_r = \int_{\rho<r}\,
\partial_t\phi, \quad \bar\phi=\frac1{2\pi}\int d\theta\,\phi\,.
\eea
 The second term vanishes, as it must, for a constant $\phi$. This is because this expression involves only, and is valid only for, the algebra of $\partial \phi$ in the ball.  

For comparison, the modular Hamiltonian of the full scalar theory is written in terms of the 
 improved, conformal, energy density for the scalar (for the conformal stress tensor such that $(T^{\textrm{conf}})_\mu^\mu=0$):
\be
T_{00}^{\textrm{conf}}=\frac{1}{2}\left((\dot \phi)^2+(\nabla\phi)^2 \right) -\frac{1}{8} \nabla^2 (\phi^2)\,.
\ee
This does not belong to the algebra of the derivatives of the scalar field.
We have 
\be
K_\phi=2\pi\int_{r<R} \frac{R^2-r^2}{2R}\, T^{\textrm{conf}}_{00}=2\pi\int_{r<R} \frac{R^2-r^2}{2R}\, T^C_{00}+\frac{\pi}{2R}\int_{r<R} \phi^2\,.
\ee
We are always neglecting boundary terms that do not change the modular flow in the double cone.\footnote{Boundary terms are important in using the modular Hamiltonian to compute the relative entropy with a regularized entanglement entropy as $S_{\textrm{rel}}=\Delta \langle K\rangle -\Delta S$ \cite{casini2015area,herzog2014universal}.} It is not difficult to see that $K_\phi-K_{\partial \phi}$ is positive for a classical wave with support in the ball at $t=0$. This must be so because the difference of modular Hamiltonians between an algebra and a subalgebra must be a positive operator, and the evaluation of the expectation values on coherent states implies the result on waves. 

\section{Entanglement entropy}
\label{ee}

The identification of radial modes of the Maxwell field with scalar ones allow us to relate entropic quantities for regions delimited by one or several spherical surfaces. The mutual information $I(R_-,R_+)$ between the interior of the sphere of radius $R_-$ and the exterior of a sphere of radius $R_+>R_-$ is given by the sum over contributions of the one dimensional radial modes. The difference between Maxwell and scalar field is only on the degeneracies of the modes:   
\begin{equation}\label{eq:modeSums1}
I^{\mathrm M}_d(R_-,R_+)=\sum_\ell N^{\mathrm M}_{\ell, d}\,I^0_{\nu_{\ell d}}(R_-,R_+)\,,\hspace{1cm} I^{\mathrm S}_d(R_-,R_+)=\sum_\ell N^{\mathrm S}_{\ell, d}\,I^0_{\nu_{\ell d}}(R_-,R_+)\,,
\end{equation}
where $I^0_{\nu_{\ell d}}(R_-,R_+)$ is the mutual information of a radial mode with Hamiltonian (\ref{eq:HV}) and where the coefficient of the position dependent mass term $\nu_{\ell d}$ is given by (\ref{opo}). The scalar degeneracy $N^{\mathrm S}_{\ell, d}$ is given by (\ref{degscalar}) for $\ell\ge 0$, and the Maxwell one by
\begin{equation}
N^{\mathrm M}_{\ell, d}=N^{\mathrm S}_{\ell,d}+N^{\mathrm T}_{\ell,d},\qquad \ell\geq1.
\end{equation}

For free fermion fields the mutual information of the radial modes is known exactly in terms of solutions of Painlev\'e  equations \cite{abate2026exact}. It is probable that similar results hold for bosonic fields, but this is not known at present. We can however proceed by noting the following relations between degeneracies for $d\ge 5$   
\begin{equation}
N^{\mathrm T}_{\ell, d}=(d-3)\, N^{\mathrm S}_{\ell, d} - N^{\mathrm S}_{\ell+1, d-2},\qquad \ell\geq1,
\end{equation}
and mass terms
\begin{equation}
 \nu_{\ell+1,d-2}=\nu_{\ell,d}\,.
\end{equation}
Therefore, rearranging the sums in (\ref{eq:modeSums1}) we get
\begin{equation}
    I^{\mathrm M}_d = (d-2)\, I^{\mathrm S}_d - I^{\mathrm S}_{d-2}- (I^0_{\nu_{1,d-2}}-I^0_{\nu_{0,d-2}}) \,, \qquad d\ge 5\,. \label{dddd}
\end{equation}
This relates the mutual information of the Maxwell field in dimension $d$ with the one of scalars in $d$ and $d-2$ dimensions, plus a term with the difference between two single radial modes. 

From this equation we can compute the logarithmic term in the entropy. The regularized entropy can be computed from the mutual information in the limit of short separating distance
\be
S(R,\delta)=\frac{1}{2}\, I(R-\delta/2,R+\delta/2)\,,\hspace{.7cm} \delta\ll R\,.
\ee
Here $\delta$ acts as short distance cutoff for the entropy. It is clear that the two mutual informations for single modes in (\ref{dddd}) have the standard logarithmic term $I\sim -1/3\log \delta$ for scalars in $d=2$ in the short $\delta$ limit. So their contribution to the logarithmic term cancels. We get for the logarithmic term in the entropy $S_{\log}\sim c \, \log(R/\delta)$ the coefficient
\be
c^{\mathrm M}_d= (d-2) \, c^S_d- c^S_{d-2} \,,
\ee
where $c^S_d$ is the logarithmic coefficient for a scalar in $d$ dimensions. 
Therefore there is no logarithmic term in odd dimensions (as happens for scalars) and the one in even dimensions can be computed from the scalar result (see for example \cite{dowker2010entanglement})
\be
c^S_d=\frac{2\,(-1)^{\frac{d}{2}-1}}{d!} \, \int_0^1 du\, u^2\, \prod_{k=1}^{d/2-1}(k^2-u^2)\,.
\ee
This gives for instance $c^{\mathrm M}_6=\frac{31}{1890}$, $c_8^{\mathrm M}=-\frac{4}{1575}$, $c^{\mathrm M}_{10}=\frac{1811}{3742200}$.

For odd dimensions the universal piece in the entropy is the constant or $F$ term, $S_{\textrm{const}}=(-1)^{(d-1)/2}\, F$. Eq. (\ref{dddd}) gives this constant in terms of the result for scalars but with the addition of the last term in the limit of short $\delta$. This term can be computed from the entropies of the single radial modes obtained in \cite{Huerta:2022tpq,Klebanov:2011gs}, and it adds to the constant term of the entropy. This gives, for example, $F^M_5\simeq 0.3696$, $F^M_7\simeq -0.0985$, $F^M_9\simeq 0.0677$, $F^M_{11}\simeq -0.0470$. Note that $F$ does not come out positive for all dimensions as in the case of known results for CFTs.

For the ordinary Maxwell field in $d=4$ the relation (\ref{dddd}) becomes instead (with $\nu_{02}=0$)
\be
I^{\mathrm M}_4 = 2\, I^{\mathrm S}_4 - 2 \,I^0_{0}\,.
\label{tito}\ee
 This case has been studied in detail in \cite{abate2026exact1}. The function $I^0_{0}$ is known exactly in this case. The expansion of the entropy is
 \be
S\sim k\,\frac{A}{\delta^2}-\frac{16}{45}\,  \log(R/\delta)+ \frac{1}{2}\, \log (\log(R/\delta))+\cdots \,.
\ee 
It contains a double log term of the cutoff related to the zero mode in (\ref{tito}) that is not present for higher dimensions.\footnote{See \cite{casini2020logarithmic} for the explanation of the mismatch of the logarithmic term with the trace anomaly coefficient.} 

 For $d=3$ the radial variable $A^{\textrm m}(r)$ is given in terms of the magnetic field for all the interval $(0,r)$ (see eqs. (\ref{35}) and (\ref{36})). This non-locality does not obstruct computing the modular Hamiltonian of the ball, but does not allow the computation of the mutual information of the Maxwell field in terms of the one for the localized radial modes. However, the case $d=3$ has been studied previously in \cite{huerta2022instability}. The mutual information of the $d=3$ Maxwell field also contains a divergent $-\frac{1}{2}\log (\log (R/\delta))$ term, and the $F$ term cannot be considered finite. This is due to the fact that the inclusion of the algebra of the Maxwell field inside the scalar one corresponds to a continuous symmetry group (infinite index inclusion) that is spontaneously broken at all scales  \cite{Casini:2019kex}.

\section{Discussion}

It is likely that there should be a DI implies CI theorem in general dimensions. The question is which are the correct assumptions for this theorem, that leave out the counterexamples. These come into different forms. The existence of a dilatation current or stress tensor is not really mandatory. The free graviton in $d=4$ (a free massless model of the curvature field $R_{\alpha\beta\gamma\delta}$) is CI and does not have any current. However,  counterexamples do not have dilatation current, as is the case of the Maxwell field in higher dimensions, which still has stress tensor. The model generated by the derivatives of a massless scalar (the Maxwell field in $d=3$) is repaired once Haag duality is imposed, completing the theory with the scalar field itself. This is automatic in the algebraic construction of the algebras as intersections of past and future light-cones. 

All these models of ``normal'' QFT lacking the relevant Noether currents are special in the sense described in \cite{Benedetti:2022zbb}. The absence of the Noether current is due to the non trivial action of the symmetry on topological operators, or, in other terms, a mixed anomaly between the symmetry and a generalized symmetry. For the Maxwell field for $d\neq 4$ this is simply the fact that the Wilson loop has a dimensionfull charge, non invariant under dilatations. The particular action of the continuous symmetry on topological operators forces the generalized symmetry to be non compact, and this should only be possible for massless free models \cite{benedetti2023charges}. Hence, it is likely that for normal theories (e.g. satisfying the split property and time slice axiom) either the currents are present or the model corresponds to a free massless field  \cite{Benedetti:2022zbb}. This should isolate the counterexamples without currents to these cases, which are also the known counterexamples of DI without CI.      

Another set of counterexamples (for any $d$) includes generalized free fields, or interacting versions that follow from algebraic holography by taking a bulk interacting QFT in AdS \cite{rehren2000algebraic}.
These generically do not have currents or stress tensor. It is important that in  this type of models
there is a large Borchers class of mutually local fields  \cite{Duetsch:2002hc}. This allows a huge ambiguity in the assignment of algebras to regions. The question of the CI of a DI generalized free field cannot be isolated from the one of the choice of local algebra. According to this choice, there may be either CI, the split property,  and no time slice axiom (as in the usual choice for AdS-CFT generalized free fields where the causal shadow algebra of the bulk free field is assigned to a boundary diamond) or DI without CI, time slice axiom, and no split property (as assigning the infinite region for all $z$ in the Poincar\'e patch coordinates) \cite{Duetsch:2002hc}. 

Looking back at figure \ref{fig1b}, it is clear that the modular flow of the diamond has the right geometric action on the time-like line joining the two tips. By Borchers' time-like tube theorem  \cite{araki1962generalization}, the result would extend to the whole diamond, and CI would be valid,  if it would extend to a time-like tube of arbitrarily small width around this time-like line. For a theory of fields this would be equivalent to having enough control on the consequences of locality of the modular flow along the line for fields of arbitrary spin in the transverse directions.

\section*{Acknowledgments}

We thank discussions with Marina Huerta, Javier Magan, Vincenzo Morinelli, Gonzalo Torroba, Nicolas Abate, Santiago Palumbo and Leandro Martinek. The work of the authors is partially supported by CONICET, CNEA and Universidad Nacional de Cuyo, Argentina.
Various AI models have been used in this work as a secondary check of the algebraic manipulation.

\appendix

\section{Vector spherical harmonics}
\label{harmonics}

A reference for vector spherical harmonics in any dimension is \cite[App.~D]{FH}. The real scalar harmonics \(Y_{\ell m}(\Omega)\) satisfy
\bea
\hspace{-1cm}&& -D_A D^A Y_{\ell m}(\Omega)=\lambda_\ell Y_{\ell m}(\Omega),\qquad
\lambda_\ell=\ell(\ell+d-3),\quad
\ell=0,1,\ldots,\\
\hspace{-1cm}&& \int_{S^{d-2}}d\Omega\,Y_{\ell m}(\Omega)Y_{\ell'm'}(\Omega)
=\delta_{\ell\ell'}\delta_{mm'}\,, \hspace{.7cm}\sum_{\ell=0}^{\infty}\sum_{m}
Y_{\ell m}(\Omega)Y_{\ell m}(\Omega')=\delta_S(\Omega,\Omega').
\eea
Here $D_A$ is the covariant derivative on the unit sphere and  \(m\) labels a complete orthonormal basis of the eigenspace at
fixed \(\ell\). The dimension of this eigenspace is 
\be
N^{\mathrm S}_{\ell,d}=\frac{(2\ell+d-3)(\ell+d-4)!}{\ell!\,(d-3)!}\,.\label{degscalar}
\ee

Arbitrary vectors on the sphere can be decomposed into (real) vector spherical harmonics \cite[Sec.~4]{vB}. These are of three types, radial, electric, and transversal magnetic ones. The radial vector harmonics are $Y^r_{\ell m}=\hat r(\Omega)Y_{\ell m}(\Omega)$,
including \(\ell=0\), with the same degeneracy and normalization as the
scalar harmonics. 

The normalized electric harmonics are the exact one-forms
\begin{equation}
Y^e_{A,\ell m}(\Omega)=\frac{D_A Y_{\ell m}(\Omega)}{\sqrt{\lambda_\ell}},
\qquad \ell\geq1.
\end{equation}
Their defining differential properties and eigenvalues are
\bea
&& D^A Y^e_{A,\ell m}(\Omega)=-\sqrt{\lambda_\ell}\,Y_{\ell m}(\Omega),\hspace{1cm}
D_A Y^e_{B,\ell m}(\Omega)-D_B Y^e_{A,\ell m}(\Omega)=0,\nonumber \\
&& -D^B D_B Y^e_{A,\ell m}(\Omega)=
[\lambda_\ell-(d-3)]Y^e_{A,\ell m}(\Omega).
\eea
Their degeneracy is \(N^{\mathrm S}_{\ell,d}\). There is no electric
\(\ell=0\) harmonic.

The transverse magnetic harmonics \(Y^{\mathrm m}_{A,\ell\sigma}(\Omega)\)
can be chosen as a complete set of real divergence-free eigen-one-forms of the Laplacian \cite[App.~A]{LS}:
\begin{equation}
D^A Y^{\mathrm m}_{A,\ell\sigma}(\Omega)=0,\hspace{1cm}
-D^B D_B Y^{\mathrm m}_{A,\ell\sigma}(\Omega)=
(\lambda_\ell-1)Y^{\mathrm m}_{A,\ell\sigma}(\Omega),
\end{equation}
where \(\ell\geq1\) and $\sigma$ labels the degenerate modes. There are a total of  
\be
N^{\mathrm T}_{\ell,d}:=\frac{\ell(\ell+d-3)(2\ell+d-3)(\ell+d-5)!}
{(d-4)!\,(\ell+1)!}
\ee
magnetic modes.

The two tangential families are orthonormal
\begin{equation}
\begin{aligned}
\int_{S^{d-2}}d\Omega\,Y^e_{A,\ell m}(\Omega)
Y^{e A}_{\ell'm'}(\Omega)&=\delta_{\ell\ell'}\delta_{mm'},\\
\int_{S^{d-2}}d\Omega\,Y^{\mathrm m}_{A,\ell\sigma}(\Omega)
Y^{\mathrm m A}_{\ell'\sigma'}(\Omega)
&=\delta_{\ell\ell'}\delta_{\sigma\sigma'},\\
\int_{S^{d-2}}d\Omega\,Y^e_{A,\ell m}(\Omega)
Y^{\mathrm m A}_{\ell'\sigma'}(\Omega)&=0.
\end{aligned}
\end{equation}
The tangential completeness relation is
\begin{equation}
\delta_A{}^{B'}(\Omega,\Omega')
=\sum_{\ell=1}^{\infty}\sum_{m}
Y^e_{A,\ell m}(\Omega)Y^{e B'}_{\ell m}(\Omega')+\sum_{\ell=1}^{\infty}\sum_{\sigma}
Y^{\mathrm m}_{A,\ell\sigma}(\Omega)
Y^{\mathrm m B'}_{\ell\sigma}(\Omega').
\end{equation}

For \(d\geq4\), the sphere \(S^{d-2}\) has no nonzero harmonic
one-forms. Its Hodge decomposition
therefore contains only an exact part and a coexact part. Here the
electric harmonics span the exact part, and the transverse harmonics
span the coexact, equivalently divergence-free, part. No additional
tangential zero modes are required.

The antisymmetric angular tensors entering the field strength are
\begin{equation}\label{situ}
\mathcal Y^{\mathrm m}_{AB,\ell\sigma}(\Omega)
=D_A Y^{\mathrm m}_{B,\ell\sigma}(\Omega)
-D_B Y^{\mathrm m}_{A,\ell\sigma}(\Omega).
\end{equation}
Their differential identity and inner products are
\bea
&& -D^A\mathcal Y^{\mathrm m}_{AB,\ell\sigma}(\Omega)
=\kappa_\ell Y^{\mathrm m}_{B,\ell\sigma}(\Omega),\hspace{.7cm}\kappa_\ell=(\ell+1)(\ell+d-4)\,,\\
&& (- D^C D_C \mathcal Y^{\mathrm m}_{\ell\sigma})_{AB}(\Omega)
=(\kappa_\ell-2(d-4)) \,\mathcal Y^{\mathrm m}_{AB,\ell\sigma}(\Omega)\,,\\
&& \frac12\int_{S^{d-2}}d\Omega\,\mathcal Y^{\mathrm m}_{AB,\ell\sigma}(\Omega)
\mathcal Y^{\mathrm m AB}_{\ell'\sigma'}(\Omega)
=\kappa_\ell\delta_{\ell\ell'}\delta_{\sigma\sigma'}.
\eea

\bibliographystyle{utphys}
\bibliography{EE}

@article{Klebanov:2011gs,
    author = "Klebanov, Igor R. and Pufu, Silviu S. and Safdi, Benjamin R.",
    title = "{F-Theorem without Supersymmetry}",
    eprint = "1105.4598",
    archivePrefix = "arXiv",
    primaryClass = "hep-th",
    reportNumber = "PUPT-2377",
    doi = "10.1007/JHEP10(2011)038",
    journal = "JHEP",
    volume = "10",
    pages = "038",
    year = "2011"
}

@article{Longo:2018nyi,
    author = "Longo, Roberto and Morinelli, Vincenzo and Preta, Francesco and Rehren, Karl-Henning",
    title = "{Split property for free massless finite helicity fields}",
    eprint = "1806.04967",
    archivePrefix = "arXiv",
    primaryClass = "math-ph",
    doi = "10.1007/s00023-019-00820-4",
    journal = "Annales Henri Poincare",
    volume = "20",
    number = "8",
    pages = "2555--2584",
    year = "2019"
}

@article{Morinelli:2019whh,
    author = "Morinelli, Vincenzo and Rehren, Karl-Henning",
    title = "{Spacelike deformations: higher-helicity fields from scalar fields}",
    eprint = "1905.08714",
    archivePrefix = "arXiv",
    primaryClass = "math-ph",
    doi = "10.1007/s11005-020-01294-w",
    journal = "Lett. Math. Phys.",
    volume = "110",
    number = "8",
    pages = "2019--2038",
    year = "2020"
}

@article{Buchholz:2006hp,
    author = "Buchholz, Detlev and D'Antoni, Claudio and Longo, Roberto",
    title = "{Nuclearity and Thermal States in Conformal Field Theory}",
    eprint = "math-ph/0603083",
    archivePrefix = "arXiv",
    doi = "10.1007/s00220-006-0127-9",
    journal = "Commun. Math. Phys.",
    volume = "270",
    pages = "267--293",
    year = "2007"
}

@article{abate2026exact,
    author = "Abate, Nicol{\'a}s and Martinek, Leandro",
    title = "{Exact mutual information for free massless fermions in any dimension}",
    eprint = "2608.23692",
    archivePrefix = "arXiv",
    primaryClass = "hep-th",
    year = "2026"
}

@article{abate2026exact1,
    author = "Abate, Nicol{\'a}s and Casini, Horacio and Huerta, Marina and Martinek, Leandro",
    title = "{Exact mutual information difference: Scalar vs Maxwell fields}",
    eprint = "2511.04742",
    archivePrefix = "arXiv",
    primaryClass = "hep-th",
    doi = "10.1103/y84p-sbbx",
    journal = "Phys. Rev. D",
    volume = "113",
    number = "12",
    pages = "125014",
    year = "2026"
}

@article{araki1962generalization,
    author = "Araki, Huzihiro",
    title = "{A generalization of Borchers' theorem}",
    journal = "Helv. Phys. Acta",
    volume = "36",
    pages = "132",
    year = "1963"
}

@article{Arias:2018tmw,
    author = "Arias, Ra{\'u}l E. and Casini, Horacio and Huerta, Marina and Pontello, Diego",
    title = "{Entropy and modular Hamiltonian for a free chiral scalar in two intervals}",
    eprint = "1809.00026",
    archivePrefix = "arXiv",
    primaryClass = "hep-th",
    doi = "10.1103/PhysRevD.98.125008",
    journal = "Phys. Rev. D",
    volume = "98",
    number = "12",
    pages = "125008",
    year = "2018"
}

@article{benedetti2023charges,
    author = "Benedetti, Valentin and Casini, Horacio and Magan, Javier M.",
    title = "{Charges in the UV completion of neutral electrodynamics}",
    eprint = "2212.11291",
    archivePrefix = "arXiv",
    primaryClass = "hep-th",
    doi = "10.1007/JHEP06(2023)095",
    journal = "JHEP",
    volume = "06",
    pages = "095",
    year = "2023"
}

@article{Benedetti:2022zbb,
    author = "Benedetti, Valentin and Casini, Horacio and Magan, Javier M.",
    title = "{Generalized symmetries and Noether{\textquoteright}s theorem in QFT}",
    eprint = "2205.03412",
    archivePrefix = "arXiv",
    primaryClass = "hep-th",
    doi = "10.1007/JHEP08(2022)304",
    journal = "JHEP",
    volume = "08",
    pages = "304",
    year = "2022"
}

@article{Bisognano:1975ih,
    author = "Bisognano, J. J and Wichmann, E. H.",
    title = "{On the Duality Condition for a Hermitian Scalar Field}",
    doi = "10.1063/1.522605",
    journal = "J. Math. Phys.",
    volume = "16",
    pages = "985--1007",
    year = "1975"
}

@article{blanco2019modular,
    author = "Blanco, David and P{\'e}rez-Nadal, Guillem",
    title = "{Modular Hamiltonian of a chiral fermion on the torus}",
    eprint = "1905.05210",
    archivePrefix = "arXiv",
    primaryClass = "hep-th",
    doi = "10.1103/PhysRevD.100.025003",
    journal = "Phys. Rev. D",
    volume = "100",
    number = "2",
    pages = "025003",
    year = "2019"
}

@article{Blanco:2013joa,
    author = "Blanco, David D. and Casini, Horacio and Hung, Ling-Yan and Myers, Robert C.",
    title = "{Relative Entropy and Holography}",
    eprint = "1305.3182",
    archivePrefix = "arXiv",
    primaryClass = "hep-th",
    doi = "10.1007/JHEP08(2013)060",
    journal = "JHEP",
    volume = "08",
    pages = "060",
    year = "2013"
}

@article{Blanco:2013lea,
    author = "Blanco, David D. and Casini, Horacio",
    title = "{Localization of Negative Energy and the Bekenstein Bound}",
    eprint = "1309.1121",
    archivePrefix = "arXiv",
    primaryClass = "hep-th",
    doi = "10.1103/PhysRevLett.111.221601",
    journal = "Phys. Rev. Lett.",
    volume = "111",
    number = "22",
    pages = "221601",
    year = "2013"
}

@article{borchers2000revolutionizing,
    author = "Borchers, H. J.",
    title = "{On revolutionizing quantum field theory with Tomita's modular theory}",
    doi = "10.1063/1.533323",
    journal = "J. Math. Phys.",
    volume = "41",
    pages = "3604--3673",
    year = "2000"
}

@article{Bousso:2015wca,
    author = "Bousso, Raphael and Fisher, Zachary and Koeller, Jason and Leichenauer, Stefan and Wall, Aron C.",
    title = "{Proof of the Quantum Null Energy Condition}",
    eprint = "1509.02542",
    archivePrefix = "arXiv",
    primaryClass = "hep-th",
    doi = "10.1103/PhysRevD.93.024017",
    journal = "Phys. Rev. D",
    volume = "93",
    number = "2",
    pages = "024017",
    year = "2016"
}

@article{casini2015area,
    author = "Casini, Horacio and Mazzitelli, F. D. and Test{\'e}, Eduardo",
    title = "{Area terms in entanglement entropy}",
    eprint = "1412.6522",
    archivePrefix = "arXiv",
    primaryClass = "hep-th",
    doi = "10.1103/PhysRevD.91.104035",
    journal = "Phys. Rev. D",
    volume = "91",
    number = "10",
    pages = "104035",
    year = "2015"
}

@article{casini2020logarithmic,
    author = "Casini, Horacio and Huerta, Marina and Mag{\'a}n, Javier M. and Pontello, Diego",
    title = "{Logarithmic coefficient of the entanglement entropy of a Maxwell field}",
    eprint = "1911.00529",
    archivePrefix = "arXiv",
    primaryClass = "hep-th",
    doi = "10.1103/PhysRevD.101.065020",
    journal = "Phys. Rev. D",
    volume = "101",
    number = "6",
    pages = "065020",
    year = "2020"
}

@article{casini2023irreversibility,
    author = "Casini, Horacio and Salazar Landea, Ignacio and Torroba, Gonzalo",
    title = "{Irreversibility, QNEC, and defects}",
    eprint = "2303.16935",
    archivePrefix = "arXiv",
    primaryClass = "hep-th",
    doi = "10.1007/JHEP07(2023)004",
    journal = "JHEP",
    volume = "07",
    pages = "004",
    year = "2023"
}

@article{Casini:2008cr,
    author = "Casini, H.",
    title = "{Relative entropy and the Bekenstein bound}",
    eprint = "0804.2182",
    archivePrefix = "arXiv",
    primaryClass = "hep-th",
    doi = "10.1088/0264-9381/25/20/205021",
    journal = "Class. Quant. Grav.",
    volume = "25",
    pages = "205021",
    year = "2008"
}

@article{Casini:2009vk,
    author = "Casini, H. and Huerta, M.",
    title = "{Reduced density matrix and internal dynamics for multicomponent regions}",
    eprint = "0903.5284",
    archivePrefix = "arXiv",
    primaryClass = "hep-th",
    doi = "10.1088/0264-9381/26/18/185005",
    journal = "Class. Quant. Grav.",
    volume = "26",
    pages = "185005",
    year = "2009"
}

@article{Casini:2011kv,
    author = "Casini, Horacio and Huerta, Marina and Myers, Robert C.",
    title = "{Towards a derivation of holographic entanglement entropy}",
    eprint = "1102.0440",
    archivePrefix = "arXiv",
    primaryClass = "hep-th",
    doi = "10.1007/JHEP05(2011)036",
    journal = "JHEP",
    volume = "05",
    pages = "036",
    year = "2011"
}

@article{Casini:2015dsg,
    author = "Casini, Horacio and Huerta, Marina",
    title = "{Entanglement entropy of a Maxwell field on the sphere}",
    eprint = "1512.06182",
    archivePrefix = "arXiv",
    primaryClass = "hep-th",
    doi = "10.1103/PhysRevD.93.105031",
    journal = "Phys. Rev. D",
    volume = "93",
    number = "10",
    pages = "105031",
    year = "2016"
}

@article{Casini:2017roe,
    author = "Casini, Horacio and Teste, Eduardo and Torroba, Gonzalo",
    title = "{Modular Hamiltonians on the null plane and the Markov property of the vacuum state}",
    eprint = "1703.10656",
    archivePrefix = "arXiv",
    primaryClass = "hep-th",
    doi = "10.1088/1751-8121/aa7eaa",
    journal = "J. Phys. A",
    volume = "50",
    number = "36",
    pages = "364001",
    year = "2017"
}

@article{Casini:2019kex,
    author = "Casini, Horacio and Huerta, Marina and Mag{\'a}n, Javier M. and Pontello, Diego",
    title = "{Entanglement entropy and superselection sectors. Part I. Global symmetries}",
    eprint = "1905.10487",
    archivePrefix = "arXiv",
    primaryClass = "hep-th",
    doi = "10.1007/JHEP02(2020)014",
    journal = "JHEP",
    volume = "02",
    pages = "014",
    year = "2020"
}

@article{ceyhan2020recovering,
    author = "Ceyhan, Fikret and Faulkner, Thomas",
    title = "{Recovering the QNEC from the ANEC}",
    eprint = "1812.04683",
    archivePrefix = "arXiv",
    primaryClass = "hep-th",
    doi = "10.1007/s00220-020-03751-y",
    journal = "Commun. Math. Phys.",
    volume = "377",
    number = "2",
    pages = "999--1045",
    year = "2020"
}

@article{dowker2010entanglement,
    author = "Dowker, J. S.",
    title = "{Entanglement entropy for even spheres}",
    eprint = "1009.3854",
    archivePrefix = "arXiv",
    primaryClass = "hep-th",
    year = "2010"
}

@article{Duetsch:2002hc,
    author = "Duetsch, Michael and Rehren, Karl-Henning",
    title = "{Generalized free fields and the AdS - CFT correspondence}",
    eprint = "math-ph/0209035",
    archivePrefix = "arXiv",
    doi = "10.1007/s00023-003-0141-9",
    journal = "Annales Henri Poincare",
    volume = "4",
    pages = "613--635",
    year = "2003"
}

@article{dymarsky2015scale,
    author = "Dymarsky, Anatoly and Komargodski, Zohar and Schwimmer, Adam and Theisen, Stefan",
    title = "{On Scale and Conformal Invariance in Four Dimensions}",
    eprint = "1309.2921",
    archivePrefix = "arXiv",
    primaryClass = "hep-th",
    doi = "10.1007/JHEP10(2015)171",
    journal = "JHEP",
    volume = "10",
    pages = "171",
    year = "2015"
}

@article{Faulkner:2013ica,
    author = "Faulkner, Thomas and Guica, Monica and Hartman, Thomas and Myers, Robert C. and Van Raamsdonk, Mark",
    title = "{Gravitation from Entanglement in Holographic CFTs}",
    eprint = "1312.7856",
    archivePrefix = "arXiv",
    primaryClass = "hep-th",
    doi = "10.1007/JHEP03(2014)051",
    journal = "JHEP",
    volume = "03",
    pages = "051",
    year = "2014"
}

@article{Faulkner:2017vdd,
    author = "Faulkner, Thomas and Lewkowycz, Aitor",
    title = "{Bulk locality from modular flow}",
    eprint = "1704.05464",
    archivePrefix = "arXiv",
    primaryClass = "hep-th",
    doi = "10.1007/JHEP07(2017)151",
    journal = "JHEP",
    volume = "07",
    pages = "151",
    year = "2017"
}

@article{FH,
    author = "Fuentealba, Oscar and Henneaux, Marc",
    title = "{Logarithmic angle-dependent gauge transformations at null infinity}",
    eprint = "2504.05385",
    archivePrefix = "arXiv",
    primaryClass = "hep-th",
    doi = "10.1007/JHEP07(2025)112",
    journal = "JHEP",
    volume = "07",
    pages = "112",
    year = "2025"
}

@article{guido1998extensions,
    author = "Guido, D. and Longo, R. and Wiesbrock, H. W.",
    title = "{Extensions of conformal nets and superselection structures}",
    eprint = "hep-th/9703129",
    archivePrefix = "arXiv",
    doi = "10.1007/s002200050297",
    journal = "Commun. Math. Phys.",
    volume = "192",
    pages = "217--244",
    year = "1998"
}

@book{haag2012local,
    author = "Haag, Rudolf",
    title = "{Local Quantum Physics: Fields, Particles, Algebras}",
    doi = "10.1007/978-3-642-61458-3",
    edition = "2nd",
    publisher = "Springer",
    address = "Berlin, Heidelberg",
    year = "1996"
}

@article{herzog2014universal,
    author = "Herzog, Christopher P.",
    title = "{Universal Thermal Corrections to Entanglement Entropy for Conformal Field Theories on Spheres}",
    eprint = "1407.1358",
    archivePrefix = "arXiv",
    primaryClass = "hep-th",
    doi = "10.1007/JHEP10(2014)028",
    journal = "JHEP",
    volume = "10",
    pages = "028",
    year = "2014"
}

@article{Hislop:1981uh,
    author = "Hislop, Peter D. and Longo, Roberto",
    title = "{Modular Structure of the Local Algebras Associated With the Free Massless Scalar Field Theory}",
    doi = "10.1007/BF01208372",
    journal = "Commun. Math. Phys.",
    volume = "84",
    pages = "71",
    year = "1982"
}

@article{hollands2025new,
    author = "Hollands, Stefan and Longo, Roberto",
    title = "{A New Proof of the QNEC}",
    eprint = "2503.04651",
    archivePrefix = "arXiv",
    primaryClass = "hep-th",
    doi = "10.1007/s00220-025-05450-y",
    journal = "Commun. Math. Phys.",
    volume = "406",
    number = "11",
    pages = "269",
    year = "2025"
}

@article{huerta2022instability,
    author = "Huerta, Marina and van der Velde, Guido",
    title = "{Instability of universal terms in the entanglement entropy}",
    eprint = "2204.09464",
    archivePrefix = "arXiv",
    primaryClass = "hep-th",
    doi = "10.1103/PhysRevD.105.125021",
    journal = "Phys. Rev. D",
    volume = "105",
    number = "12",
    pages = "125021",
    year = "2022"
}

@article{Huerta:2022tpq,
    author = "Huerta, Marina and van der Velde, Guido",
    title = "{Modular Hamiltonian of the scalar in the semi infinite line: dimensional reduction for spherically symmetric regions}",
    eprint = "2301.00294",
    archivePrefix = "arXiv",
    primaryClass = "hep-th",
    doi = "10.1007/JHEP06(2023)097",
    journal = "JHEP",
    volume = "06",
    pages = "097",
    year = "2023"
}

@article{Jafferis:2015del,
    author = "Jafferis, Daniel L. and Lewkowycz, Aitor and Maldacena, Juan and Suh, S. Josephine",
    title = "{Relative entropy equals bulk relative entropy}",
    eprint = "1512.06431",
    archivePrefix = "arXiv",
    primaryClass = "hep-th",
    doi = "10.1007/JHEP06(2016)004",
    journal = "JHEP",
    volume = "06",
    pages = "004",
    year = "2016"
}

@article{LS,
    author = "Loganayagam, R. and Shetye, Omkar",
    title = "{Influence phase of a dS observer. Part II. Electromagnetism}",
    eprint = "2503.00135",
    archivePrefix = "arXiv",
    primaryClass = "hep-th",
    doi = "10.1007/JHEP08(2025)027",
    journal = "JHEP",
    volume = "08",
    pages = "027",
    year = "2025"
}

@article{morinelli2019scale,
    author = "Morinelli, Vincenzo and Tanimoto, Yoh",
    title = "{{Scale and M{\"o}bius Covariance in Two-Dimensional Haag{\textendash}Kastler Net}}",
    eprint = "1807.04707",
    archivePrefix = "arXiv",
    primaryClass = "math-ph",
    doi = "10.1007/s00220-019-03410-x",
    journal = "Commun. Math. Phys.",
    volume = "371",
    number = "2",
    pages = "619--650",
    year = "2019"
}

@article{nakayama2013lecture,
    author = "Nakayama, Yu",
    title = "{Scale invariance vs conformal invariance}",
    eprint = "1302.0884",
    archivePrefix = "arXiv",
    primaryClass = "hep-th",
    doi = "10.1016/j.physrep.2014.12.003",
    journal = "Phys. Rept.",
    volume = "569",
    pages = "1--93",
    year = "2015"
}

@article{nakayama2026lecturenotesopenaipaper,
    author = "Nakayama, Yu",
    title = "{Lecture Notes on OpenAI paper ''Scale and conformal symmetry in four-dimensional operational quantum field theory''}",
    eprint = "2611.39283",
    archivePrefix = "arXiv",
    primaryClass = "hep-th",
    year = "2026"
}

@misc{openai2026scale,
    author = "{OpenAI}",
    title = "{Scale and conformal symmetry in four-dimensional operational quantum field theory}",
    howpublished = "{OpenAI Math Release preprint, 26 September}",
    url = "https://github.com/openai/math",
    year = "2026"
}

@article{polchinski1988scale,
    author = "Polchinski, Joseph",
    title = "{Scale and Conformal Invariance in Quantum Field Theory}",
    doi = "10.1016/0550-3213(88)90179-4",
    journal = "Nucl. Phys. B",
    volume = "303",
    pages = "226--236",
    year = "1988"
}

@article{rehren2000algebraic,
    author = "Rehren, Karl-Henning",
    title = "{Algebraic holography}",
    eprint = "hep-th/9905179",
    archivePrefix = "arXiv",
    doi = "10.1007/PL00001009",
    journal = "Annales Henri Poincare",
    volume = "1",
    pages = "607--623",
    year = "2000"
}

@techreport{roberts1974spontaneously,
    author = "Roberts, John E.",
    title = "{Spontaneously Broken Gauge Symmetries and Superselection Rules}",
    number = "CPT-74/P.665-MARSEILLE",
    institution = "Centre National de la Recherche Scientifique, Marseille",
    year = "1974"
}

@article{Valentin,
    author = "Benedetti, Valentin and Casini, Horacio",
    title = "{Entanglement entropy of linearized gravitons in a sphere}",
    eprint = "1908.01800",
    archivePrefix = "arXiv",
    primaryClass = "hep-th",
    doi = "10.1103/PhysRevD.101.045004",
    journal = "Phys. Rev. D",
    volume = "101",
    number = "4",
    pages = "045004",
    year = "2020"
}

@article{vB,
    author = "von Brecht, James H.",
    title = "{Localization and vector spherical harmonics}",
    doi = "10.1016/j.jde.2015.09.041",
    journal = "J. Differential Equations",
    volume = "260",
    number = "2",
    pages = "1622--1655",
    year = "2016"
}

\end{document}